\documentclass[12pt,a4paper]{article}
 \usepackage{amsmath,amstext,amssymb,amscd}

\begin{document}

\title{Each complete lattice is a lattice of stable systems}
\author{Danilov V.I.\thanks{Central Economics and Mathematics Institute of RAS, Moscow, Russia; e-mail: vdanilov43@mail.ru}}
\date{\today}
\maketitle

\begin{abstract}

In the short note, we show that any complete lattice can be represented by the lattice of stable sets in the stability problem with a bipartite contract graph and Plott choice functions for participants.


\end{abstract}

\emph{Stability.}
Let us begin with stability. Consider two sets $F$ and $W$, representing firms and workers, respectively. Let  $E$ be the set of all potential contracts between them. More precisely, there is a mapping $\pi:E\to F\times W$; $\pi(e)=(f,w)$ indicates that $e$ is a contract between firm $f$ and worker $w$.

Next, $E(f)$ denotes the set of contracts available to firm $f$, which is the union of sets $\pi ^{-1}(f,w)$ over all workers $w$. Similarly, $E(w)$ is defined. For each set $E(f)$, a choice function $C_f$ is provided. Likewise, for each $w$ a choice function $C_w$ on $E(e)$ is given.

A \emph{choice function} (CF, for short) on an arbitrary set $X$ is a mapping $C:2^X\to 2^X$ that satisfies $C(A)\subseteq A$ for any $A \subseteq X$. In other words, $C$ is a contractive operator.
We will assume that all choice functions in this problem adhere to the `path independence' condition from \cite{P}: for any $A$ and $B$ ($\subseteq X$)
$$
                                C(A\cup B)=C(C(A)\cup B).
                                                                   $$
      We refer to these CFs as \emph{Plott functions}.

In this context, a subset $S\subseteq E$ is called \emph{stable}, or a \emph{stable system of contracts}, if it satisfies two following conditions:

1) individual rationality. For any agent $a$ (firm or worker), $C_a(S(a))=S(a)$. (Of course, $S(a)$ means $S\cap E(a)$.)

2) the absence of blocking contracts.

A contract $e$ between $f$ and $w$ \emph{blocks} a system $S \subseteq E$ if $e \notin S$, but $e \in C_f(S(f) \cup e)$ and $e \in C_w(S(w) \cup e)$. In simpler terms, the contract $e$ is desirable to both $f$ and $w$.

The set of stable systems is denoted as {\bf St}. Each agent $a$ can assess these systems using the partial order $\preceq_a$ introduced by Blair \cite{B-88}. For stable systems $S$ and $T$, we write $S\preceq_a T$ if
      $$
                            C_a(S(a)\cup T(a))=C_a(T(a)).
      $$
$\preceq _F$ means the intersection of all $\preceq _f$, where $f\in F$. Similarly, $\preceq _W$. Thus, the set {\bf St} has two natural orders: $\preceq _F$ and $\preceq _W$.

The main facts about this situation are (see \cite{B-88, Dan-25}):

1. The orders $\preceq_F$ and $\preceq_W$ on set {\bf St} are opposite to each other.

2. The set {\bf St}, with respect to these orders, is a complete lattice (and, in particular, it is non-empty).\medskip

\emph{Inverse problem.}
Immediately after receiving this result, Blair \cite{B-88} wrote: `The problem of characterizing the lattices which can occur here is open.' He gave in \cite{B-84} a partial answer. If $L$ is a finite distributive lattice, it can be implemented as a stable matching lattice (that is, where the choice functions for agents are given by a linear order). He also gave examples of when such a lattice was not distributive.

Recently, En and Faenza  \cite{EF} showed that any finite lattice can be represented by the lattice of stable matchings. The proof was quite complicated and circuitous. I want to demonstrate here that this assertion holds for all complete lattices. What is even more significant, in my view, is that the solution turns out to be incredibly simple and does not require intricate constructions. All the ingredients have been known for quite some time. I think that psychological barrier was that nobody, including myself, could have anticipated that the response would be so straightforward. AI, free of these biases, would certainly have discovered the answer instantly.

We can simplify our analysis by combining all firms into a single entity called Firm and all workers into a single entity called Worker. For brevity, we will proceed under this assumption. In this simplified framework, we have two participants, Firm with a CF $F$ and Worker with a CF $W$, interacting through a set of contracts $X$.  As previously noted, the set of stable outcomes {\bf{St}}, equipped with two opposite orders $\preceq_F$ and $\preceq_W$, forms a complete lattice.

The inverse task is to construct a contract set $X$ and two Plott functions on it, such that the resulting lattice of stable sets, {\bf St}, is isomorphic to a given complete lattice $L$.

The main idea is that these two CFs are constructed using two opposite orders on some set $X$. That is enough to use choice functions given by two opposite orders of a poset. Moreover, this poset will be, in a sense, the most primitive: any chain contains no more than two elements. It is       essentially a bipartite graph, with the upper part being more interesting for Firm, and the lower part being more important to Worker.\medskip

\emph{Anti-chains.}
Although the further theory holds for any poset with finite chains, in order to focus on a specific task, we will suppose that our poset is bipartite. This means that the poset $(P,\le)$ has only two levels: the upper $U$ and the lower $D$, and $x<y$ implies that $x\in D$, and $y\in U$.

Now let's assume that $P$ is the contract set between Firm and Worker, that Firm has the order  $\le$ on the contracts, and Worker has the opposite order $\ge$. How stable systems are in this simple situation? The answer is simple enough:\medskip

\textbf{Proposition 1.} \emph{A subset $S\subseteq P$ is stable if and only if $S$ is a maximal antichain in the poset $P$.}
\medskip

Indeed, let $S\subseteq P$ be a stable system. Individual rationality says that all the elements of $S$ are incomparable with each other. That is $S$ is an antichain in the poset $P$. If it could be increased, by adding some (incomparable with $S$) element $p\in P$, then this element would block $S$. In fact, it would be desirable for both Firm and Worker. Because it would be maximal element in the set $S\cup p$. As well as minimal one in the same set.

Conversely, if $A$ is a maximal antichain in $P$, then the individual rationality is obvious. Let's check the nonblockability. Let $p\notin A$. In force of maximality of the antichain $A$, this $p$ is comparable to some element $a$ from $A$. For example, $a<p$, that is, $p$ is better than $a$ for Firm. But then it is worse than $a$ for Worker, because they have opposite orders. So $p$ does not block $A$. $\Box$

(Note that this reasoning holds for any poset.)

So, the set {\bf St} of stable systems coincides with the set $MA(P)$ of maximal antichains. Let's now look at the Firm's order. Let $A$ and $B$ be two  maximal antichains in $P$. $A\preceq _F B$ means that all maximal  elements in the set $A\cup B$ are contained in $B$. That is, for any $a\in A$ there exists $b\in B$ such that $a\le b$. But this is precisely the canonical order on the set $MA(P)$.\medskip

\textbf{Corollary.} \emph{The poset {\bf St} coincides with the poset $MA(P)$ of maximal antichains.}\medskip

\emph{Final step.} According to Google, Behrendt \cite{Be} proved that \emph{any complete lattice is realized as the lattice of maximal antichains of some poset of the height one}. This is closely related to  Birkhoff's theorem \cite{Bi} that any complete lattice is realized by a closure operator. As well as to McNeille's completion.

Since I haven't been able to get to Behrendt's article, I have to give a shot explain of the construction.

Let $L$ be a complete lattice. Let us fix some realization of $L$ by `open' subsets of some set $X$. That is an (injective) mapping $U:L\to 2^X$, such that $U(\vee _i l_i)=\cup_i U(l_i)$
for any family $(l_i)$ elements of $L$. In particular, $U(0_L)=\emptyset$. Images of the elements naturally consider as open.\medskip

\textbf{An example} of such an implementation: let $U(l)=\{l'\in L, \ l \nleq l'\} = L-\uparrow \!\! l$, where $\uparrow \!\! l$ is the upper cone of $l$. Then 
$$\cup_i U(l_i)=L-\cup_i(L-\uparrow \!\! l_i)=L-\cap_i(\uparrow \!\! l_i)=L-\uparrow \!\! (\vee_i l_i)=U(\vee_i l_i).$$ 

Now we form a bipartite graph-poset $P$ with the upper part $L$ and the lower part $X$. We draw an arrow from $x\in X$ to $l\in L$ if $x\in U(l)$. Let's explore the maximal antichains of this poset. Specifically, we aim to connect them with the elements of the lattice $L$.

Let $l\in L$. Consider the following subset $A(l)$ in our bipartite poset $P$. The upper part of it is $\downarrow \!\! l=\{l', l' \le l\}$, the lower cone of $l$; the lower part of it is the complement of $U(l)$, that is, $X-U(l)$. Let us note that the upper node $0_L$ lies in every $A(l)$.  \medskip

\textbf{Proposition 2.} \emph{$A(l)$ is a maximal antichain in $P$. Moreover, the mapping $A:L \to MA(P)$ is isomorphism of the posets.}\medskip

Clearly, that $A(l)$ is an antichain, and a maximal one. Because any element from $P$ is comparable to some element from $A(l)$. If it is at the bottom, this is obvious.
If it's at the top, then we can assume that it is incomparable with $l$. But this means that $U(l')$ is not contained in $U(l)$, i.e., there exists an element $x'$ from the lower part of $A(l)$ which  is connected to $l'$.

Thus, we have verified that $A(l)$ is a maximal antichain in $P$ for any $l\in L$.

Conversely, let $A$ be a maximal antichain in the poset $P$. Consider its upper part $A_1=A\cap L$. Note that $A_1$ is not empty because it contains the vertex $0_L$.  We claim that $A$ has the form $A(l)$, where $l=\vee A_1$.

Indeed, let $U=\{x\in X, \ x\le _P l \text{ for some } l\in A_1\}$; this is the union of $U(l)$ over all $l$ in $A_1$. Therefore, $U=U(l)$, where $l=\vee A_1$. In force to maximality of the  antichain, the lower part of $A$ must include the complement of $U$, that is   $X-U$. And nothing else. As to the upper part, it is clear that $A_1 \le l$. Conversely, if $l'\le l$ then $U(l')\subseteq U(l)$ so $l'$ is incomparable with everything in $A$ and belongs to $A$ by maximality of the antichain.

That is, $A$ has the form $A(l)$. It is easy to see that the constructed bijection $A:L \to MA(P)$ is an isomorphism of the posets. $\Box$

      \end{document}